\documentclass[journal]{IEEEtran}
\usepackage{amsmath,amsfonts,mathtools}
\usepackage{algorithm}
\usepackage{array}
\usepackage{textcomp}
\usepackage{stfloats}
\usepackage{url}
\usepackage{verbatim}
\usepackage{graphicx}
\usepackage{cite}
\usepackage{algpseudocode}
\usepackage{xcolor}
\usepackage{enumitem}
\usepackage{multirow}
\usepackage{subcaption}
\usepackage{orcidlink}
\usepackage[utf8]{inputenc}
\usepackage{booktabs}
\usepackage{threeparttable}
\usepackage[normalem]{ulem} 

\begin{document}

%\title{Accelerated Composite Reliability Assessment via a\\[-0.4em] Reinforcement Learning-Driven Graph Neural Network\\[-0.4em] Surrogate for Nonlinear Optimal Power Flow}

\title{Accelerated Composite Reliability Assessment Using Shielded Reinforcement Learning}

\author{Fernando A. Assis\textsuperscript{*}\,\orcidlink{0000-0001-6064-4666},~\IEEEmembership{Member,~IEEE},
        Marcos Netto\,\orcidlink{0000-0001-7002-3345},~\IEEEmembership{Senior Member,~IEEE},
        Arnob Ghosh\,\orcidlink{0000-0003-0793-7536},~\IEEEmembership{Member,~IEEE}

% ====== TO SAVE SPACE FOR INITIAL SUBMISSION 
% ====== WE CAN ADD THE FULL "THANKS BLOCK" AFTER THE INITIAL SUBMISSION
% \thanks{This work was supported in part by CAPES Foundation and in part by FAPEMIG under grant APQ-04336-23. F. A. Assis is with the Department of Electrical Engineering, Federal University of São João del-Rei, São João del-Rei, MG 36307-352, Brazil (email: fernandoassis@ufsj.edu.br). During this work, F. A. Assis was with the Department of Electrical and Computer Engineering, New Jersey Institute of Technology, Newark, NJ 07102 USA. M. Netto and A. Ghosh are with the Department of Electrical and Computer Engineering, New Jersey Institute of Technology, Newark, NJ 07102 USA (email: marcos.netto@njit.edu; arnob.ghosh@njit.edu).}
% \thanks{*Corresponding author: F.~A.~Assis.}}
\thanks{F. A. Assis is with the Department of Electrical Engineering, Federal University of São João del-Rei, São João del-Rei, MG 36307-352, Brazil. M. Netto and A. Ghosh are with the Department of Electrical and Computer Engineering, New Jersey Institute of Technology, Newark, NJ 07102, USA.}}

% The paper headers
%\markboth{Journal of \LaTeX\ Class Files,~Vol.~14, No.~8, August~2021}%
%{Shell \MakeLowercase{\textit{et al.}}: A Sample Article Using IEEEtran.cls for IEEE Journals}

%\IEEEpubid{0000--0000/00\$00.00~\copyright~2021 IEEE}
% Remember, if you use this you must call \IEEEpubidadjcol in the second
% column for its text to clear the IEEEpubid mark.

% ===========================================================================================================================================
\maketitle 

\begin{abstract}
This paper develops a power system composite reliability assessment framework that accelerates non-sequential Monte Carlo simulations. It proposes a reinforcement learning-driven graph neural network surrogate for nonlinear optimal power flow (AC-OPF). To model generation rescheduling, voltage setpoints, and load shedding within the surrogate, the decision policy is formulated as a constrained contextual bandit problem, initialized via a supervised warm start, and optimized through a primal–dual Lagrangian proximal policy optimization algorithm. The framework incorporates an optimization-free power flow screening stage alongside a fallback solver shield to adapt to varying network topologies and ensure accurate reliability index estimation. Tested on the modified Wood–Wollenberg 6-bus, IEEE-RTS 24-bus, and Illinois 200-bus systems, the proposed approach achieves a $3.7$--$4.5\times$ speedup in total computation time over conventional AC-OPF solvers while preserving statistical precision. Furthermore, on the larger systems, it requires $6$–$13\times$ fewer fallback AC-OPF solutions than purely supervised surrogates.
\end{abstract}


\vspace{-10pt}

% ===========================================================================================================================================
\section{Introduction}
\label{sec:introduction}

\IEEEPARstart{P}{ower} system composite reliability assessment evaluates the combined ability of a power grid's generation and transmission facilities to supply adequate and secure electrical energy to major load centers \cite{Singh2019}. A probabilistic assessment \cite{Allan2000}, in particular, treats system variables and events (such as load variations, component failures, and intermittent renewable generation) as random variables and has been encouraged by the North American Electric Reliability Corporation \cite{NERC2016}.

Computing reliability metrics for a probabilistic assessment requires generating and evaluating thousands of operating conditions, typically via Monte Carlo simulation \cite{Billinton_1994}. Hence, computational efficiency is critical. Each sampled operating condition requires a standard power flow solution, and if operational constraints (e.g., transmission line capacity) are violated, corrective actions via optimal power flow are required.

Optimal power flow solutions are computationally expensive. To keep probabilistic reliability assessment tractable, it has traditionally relied on linear optimal power flow (LOPF) formulations. Even with LOPF, the computational burden remains substantial \cite{Yarramsetty-2025}. To reduce this burden, researchers have proposed various acceleration techniques, including variance-reduction methods \cite{Manso-2024}, binary logistic regression \cite{Campos-2022}, and intelligent population methods \cite{Firouzi-2022}.

Although these acceleration strategies provide significant computational gains, their reliance on LOPF formulations neglects critical physical aspects of power system operation, including voltage constraints, reactive power capabilities, and voltage stability margins \cite{Abedi-2020}. Accurately representing power system operational limits requires full nonlinear optimal power flow (AC-OPF) formulations. However, solving AC-OPF for every sampled state substantially increases the computational burden \cite{Abedi-2020}, rendering the resulting approaches impractical for realistically sized power systems.

Outside the reliability assessment area, in operational planning, surrogate models have been proposed to approximate AC-OPF solutions and reduce conventional solver costs, often using deep neural networks trained via supervised learning (SL) \cite{Khaloie-2025, Zamzam-2020, Pan-2023}. Because power systems are naturally represented as graphs, graph neural networks (GNNs) have attracted attention for their equivariance to bus relabeling and their ability to handle varying topologies \cite{Dolatyabi-2025}. These characteristics have motivated GNN applications in power system optimization (including AC-OPF \cite{Owerko-2020}) and in identifying risky operating conditions for short-term security assessment \cite{Zhang-2025}.

In the context of AC-OPF surrogates, reinforcement learning (RL) has gained considerable attention in recent years. Various RL algorithms have shown promise for accelerating AC-OPF solutions. Yan and Xu \cite{Yan-2020, Yan-2022} proposed deep deterministic policy gradient-based frameworks for preventive security-constrained AC-OPF, handling system constraints via Lagrangian relaxation and primal-dual optimization. Woo \textit{et al.} \cite{Woo-2020} employed a twin delayed deep deterministic policy gradient agent to approximate AC-OPF solutions, achieving significant computational speedups while maintaining feasibility. More recently, Yi \textit{et al.} \cite{Yi-2024} introduced a knowledge--data-driven RL framework based on a soft actor-critic algorithm with a safety layer to enforce feasibility during sequential operation. These works demonstrate the potential of RL-based surrogates to accelerate AC-OPF solutions. However, they target operational applications such as economic dispatch, security-constrained OPF, and real-time control rather than composite reliability assessment. 

% Zhou \textit{et al.} \cite{Zhou-2022} proposed a Proximal Policy Optimization (PPO)-based framework for security-constrained AC-OPF considering renewable generation uncertainty and $N-1$ contingencies. 

Consequently, existing surrogate models typically consider only load and generation uncertainties or restrict contingency representation to predefined sets (e.g., $N-1$ criterion). They are also agnostic to reliability indices, which are derived from load-shedding events. Furthermore, unlike other applications, adequacy evaluation in reliability assessment focuses on minimizing load shedding, allowing multiple dispatch solutions to be equally optimal for zero-load-shedding states. In this setting, supervised learning (SL) models rigidly imitate deterministic, boundary-adjacent solver paths, whereas RL explores the state–action space through reward-driven trial and error to optimize adequacy directly. This flexibility allows an RL surrogate to select any valid dispatch and learn policies with larger safety margins away from binding constraints, making it far less susceptible to constraint violations caused by function-approximation errors.

To the authors' knowledge, the only proposed application of RL-based OPF surrogates to composite reliability assessment is by Solheim, H{\o}verstad, and Korp{\aa}s \cite{Solheim-2023, Solheim-2024}, and it is limited to LOPF formulations. Developing accurate and efficient AC-OPF surrogates for composite reliability assessment remains an open problem. This paper addresses this gap and proposes an efficient composite reliability assessment framework based on a reinforcement learning-driven graph neural network (RL-GNN) surrogate model to accelerate AC-OPF evaluations within a non-sequential Monte Carlo simulation (NS-MCS) environment. The proposed training approach combines a supervised warm-start initialization to mitigate high-variance exploration during the initial training stage with a constrained contextual bandit formulation optimized through a primal-dual Lagrangian proximal policy optimization (PPO) algorithm, exploiting the independent and identically distributed (i.i.d.) nature of NS-MCS samples to reduce training complexity and data requirements. The main contributions are summarized as follows:

% To further improve computational efficiency, an initial unoptimized nonlinear power flow (AC-PF) screening stage identifies sampled states with operational constraint violations, directly classifies violation-free states as feasible, and forwards violating states to the RL-GNN for corrective control. A solver-shielded architecture then redirects infeasible RL-GNN actions to a conventional AC-OPF solver, preserving reliability-index accuracy.

\begin{itemize}
\item We develop an RL-GNN surrogate for the AC-OPF adequacy model in NS-MCS. Existing RL-based surrogates for reliability assessment use LOPF~\cite{Solheim-2023, Solheim-2024}. From the screening AC power flow (AC-PF) solution, encoded as graph features, the policy proposes generator voltage and active power setpoints and, where needed, load shedding. A second AC-PF verifies each proposal, and the AC-OPF fallback shield solves every state not verified as adequate, including all states with load shedding.
\item We formulate training as a constrained contextual bandit: NS-MCS states are i.i.d., so each episode is a single step. A supervised warm start precedes primal-dual Lagrangian PPO. Because any feasible operating point with zero load shedding makes a state adequate, the policy can settle on points inside the limits. SL imitates AC-OPF solutions, which tend to sit on binding constraints, where small approximation errors become violations.
\end{itemize}

This paper is organized as follows. Section~\ref{sec:compositereliabilityassessment} reviews the fundamentals of composite reliability assessment. Section~\ref{sec:gnn_models} develops the GNN architecture for the proposed framework. Section~\ref{sec:LagrangianPPOframework} then devises a primal-dual Lagrangian PPO training algorithm with supervised warm-start initialization. Finally, Section~\ref{sec:reliability_deployment} proposes an accelerated probabilistic composite reliability assessment using shielded reinforcement learning. Section~\ref{sec:results} presents numerical results and discussion from case studies across diverse power systems. Section~\ref{sec:conclusion} concludes and outlines directions for future research.

% ===========================================================================================================================================

\section{Composite Reliability Assessment}
\label{sec:compositereliabilityassessment}

We use NS-MCS \cite{Billinton_1994} to generate $N$ i.i.d. system states,\footnote{In composite reliability assessment, the system's state (see \cite{Billinton1996}, Chapter 6) is a specific combination of component availabilities (working or out-of-service) and system operating conditions (generation availability and load levels) that determines the network's ability to meet customer load.\label{fn:1}} denoted by $s_k$, $k\in\{1,2,\dots,N\}$. For each state, we sample the statuses of system components (transmission lines, transformers, and generators) and the load level from their respective probability distributions.

An estimate of a reliability index is obtained by taking the arithmetic mean of a function $f(\cdot)$ evaluated over $N$ samples,
\begin{equation}
    %\widehat{\mu} = \mathbb{E}[f(\mathrm{S})]=\frac{1}{N}\sum_{k=1}^{N}f(s_k). \label{eq:EF}
    \widehat{\mu} = \frac{1}{N}\sum_{k=1}^{N}f(s_k). \label{eq:EF}
\end{equation}

For the loss of load probability (LOLP) and expected power not supplied (EPNS) reliability indices,
\begin{align}
f(s_k) \eqqcolon f_{\text{LOLP}}(s_k) &=\! \begin{cases}1 & \text{if $s_k$ is a failure state} \\ 0 & \text{otherwise} \end{cases} \label{eq:LOLP} \\ 
f(s_k) \eqqcolon f_{\text{EPNS}}(s_k) &=\! \begin{cases} P_{\text{shed},s_k}^{\text{MW}} & \text{if $s_k$ is a failure state}\\ 0 & \text{otherwise} \end{cases} \label{eq:EPNS}
\end{align}
where $P_{\text{shed},s_k}^{\text{MW}}$ denotes the load shed (in MW) in state $s_k$. A failure state is an operating condition in which the combined generation and transmission network (composite system) cannot meet total customer demand or violates operational and security constraints.

The statistical uncertainty in $\widehat{\mu}$ is given by its variance, 
\begin{equation}
    %\text{Var}(\widehat{\mu}) = \mathbb{E}[(f(\mathrm{S}))^2] - (\mathbb{E}[f(\mathrm{S})])^2.
    \widehat{\text{Var}}(\hat{\mu}) = \frac{1}{N(N-1)} \sum_{k=1}^{N} \left(f(s_k) - \hat{\mu}\right)^2.
\end{equation}

For reliability assessment, it is common practice to use the coefficient of variation,
\begin{equation}
\label{eq:beta}
    %\beta_{\widehat{\mu}} = \sqrt{\text{Var}(\widehat{\mu})} \mathbin{\Big/} \widehat{\mu},
    \beta_{\widehat{\mu}} = \sqrt{\widehat{\text{Var}}(\hat{\mu}) } \mathbin{\Big/} \widehat{\mu},
\end{equation}
which serves as a convergence criterion for the reliability index estimates obtained with \eqref{eq:EF}.

Algorithm \ref{Alg:NS-SMC} shows the NS-MCS standard procedure \cite{Billinton_1994}, where $\beta_{\text{tol}}$ is the tolerance threshold for $\beta_{\widehat{\mu}}$. In this paper, $\beta_{\text{tol}} = 0.05$. The most computationally demanding step is the static adequacy evaluation, line 5 of Algorithm \ref{Alg:NS-SMC}. In this step, one evaluates each sampled state using a power flow algorithm; if violation of operational constraints triggers corrective actions (that is, generation redispatch) to determine whether the system can fully supply the load within operational constraints. Traditionally, corrective actions rely on a LOPF formulation to reduce computational cost.

% ----------------------
% Algorithm 1
\begin{algorithm}[!t]
\caption{Standard NS-MCS for power system reliability}
\footnotesize
\begin{algorithmic}[1]
\State Set $\beta_{\text{tol}}$ and initialize $k \gets 0$ and $\beta_{\widehat{\mu}} \gets 1$
    \While {$\beta_{\widehat{\mu}} > \beta_{\text{tol}}$}
        \State $k \gets k + 1$
        \State Sample a system state $s_k$
        \State Evaluate the static adequacy of $s_k$
        \State Compute $f(s_k)$ and update $\widehat{\mu}$ and $\beta_{\widehat{\mu}}$
    \EndWhile
    \Statex \textbf{Output:} Probabilistic reliability indices $\widehat{\mu}_{\text{LOLP}}$ and $\widehat{\mu}_{\text{EPNS}}$
\end{algorithmic}
\label{Alg:NS-SMC}
\end{algorithm}

Conversely, we consider a full nonlinear model to assess static adequacy and support more accurate planning decisions for modern power systems. We first evaluate each state with an AC-PF, solved by the Newton-Raphson method. If the AC-PF converges and satisfies all operational limits without corrective actions, the state is adequate as is, with zero load shedding. Otherwise, we apply corrective actions using either the RL-GNN model, whose architecture and training are described in Sections~\ref{sec:gnn_models} and~\ref{sec:LagrangianPPOframework}, respectively, or an AC-OPF solver (e.g., interior-point method), using the following formulation:
\begin{equation}
\min_{\theta,\, V,\, P_g,\, Q_g,\, P_r} \quad \sum_{i \in \mathcal{B}_D} c_{r,i} \cdot P_{r,i}
\label{eq:ACopf_fo}
\end{equation}
\addtocounter{equation}{-1}
\vspace{-.2cm}
\begin{subequations}
\begin{align}
\text{s.t.:}\quad
\sum_{(ij) \in \mathcal{L}_i} P_{ij} + P_{g,i} + P_{r,i} &= P_{d,i} \quad& \forall i \in \mathcal{B}
\label{eq:ACopf_Pnetpower} \\
\sum_{(ij) \in \mathcal{L}_i} Q_{ij} + Q_{g,i} + Q_{i}^{\text{sh}} &= Q_{d,i} \quad& \forall i \in \mathcal{B}
\label{eq:ACopf_Qnetpower} \\
|S_{ij}| &\leq S_{ij}^{\mathrm{max}}
\quad& \forall (ij) \in \mathcal{L}
\label{eq:ACopf_flowmax} \\
V_{i}^{\mathrm{min}} \leq V_{i} &\leq V_{i}^{\mathrm{max}}
\quad& \forall i \in \mathcal{B} \label{eq:ACopf_Vlimits} \\
P_{g,i}^{\mathrm{min}} \leq P_{g,i} &\leq P_{g,i}^{\mathrm{max}}
\quad& \forall i \in \mathcal{B}_G \label{eq:ACopf_pglimit} \\
Q_{g,i}^{\mathrm{min}} \leq Q_{g,i} &\leq Q_{g,i}^{\mathrm{max}}
\quad& \forall i \in \mathcal{B}_G \label{eq:ACopf_qglimit} \\
0 \leq P_{r,i} &\leq P_{d,i}
\quad& \forall i \in \mathcal{B}_D
\label{eq:ACopf_prlimit}
\end{align}
\end{subequations}
where the set of buses $\mathcal{B}=\mathcal{B}_G\cup\mathcal{B}_D$, with $\mathcal{B}_G$ and $\mathcal{B}_D$ the generator and load subsets; $\mathcal{L}$ is the set of all circuits (that is, transformers and transmission lines), and $\mathcal{L}_i$ denotes a subset of circuits directly connected to bus $i$. At bus $i$, $P_{g,i}/Q_{g,i}$ and $P_{d,i}/Q_{d,i}$ are the real/reactive power generation and demand, respectively; $Q_{i}^{\text{sh}}$ is the shunt reactive power; $P_{r,i}$ is the load shedding with unit cost $c_{r,i}$; and $V_{i}/\theta_{i}$ are the voltage magnitude/phase angle. $S_{ij}$ denotes the apparent power flow on circuit $(ij)$, whereas the superscripts $\min$ and $\max$ denote the lower and upper limits of the corresponding variables.

Note that composite reliability assessment ignores generation dispatch costs. %The AC-OPF objective function minimizes load shedding subject to operational constraints. 
Consequently, in states with zero load shedding, multiple feasible generation dispatches are equally optimal. This means a surrogate model need not replicate the exact solution of a conventional solver; it only needs to identify any feasible operating point with zero load shedding.

% ===========================================================================================================================================
\section{Graph Neural Network Architecture}
\label{sec:gnn_models}

We represent a sample state $s_k$ as an attributed graph $\mathcal{G}_k = (\mathcal{B}, \mathcal{L}_k, \mathbf{X}_k, \mathbf{E}_k)$ obtained from a preliminary AC-PF solution. $\mathbf{X}_k$ collects node features $\mathbf{x}_i\in\mathbb{R}^{10}$ across all buses $i \in \mathcal{B}$, see Table~\ref{tab:node_features}. $\mathbf{E}_k$ collects edge features $\mathbf{e}_{ij}\in\mathbb{R}^{3}$ for the subset of circuits in $\mathcal{L}$ sampled as ``working" in state $s_k$, cf. footnote\footref{fn:1},
\begin{equation}
    \mathbf{e}_{ij} = \left[ \delta S_{ij},\, g_{ij} / g^{\max},\, b_{ij} / b^{\max} \right]^\mathsf{T},
    \label{eq:eij}
\end{equation}
where $\delta S_{ij} = \max(0,\, |S_{ij}| - S_{ij}^{\max}) / S_{ij}^{\max}$ denotes the scaled overload; $g_{ij} / g^{\max}$ and $b_{ij} / b^{\max}$ denote the conductance and susceptance, respectively, scaled using the maximum value across all transformers and transmission lines in the system. Sampled ``out-of-service" circuits are removed from $\mathcal{L}$ to reflect topological changes. 

\begin{figure}
    \centering
    \includegraphics[width=1.0\linewidth]{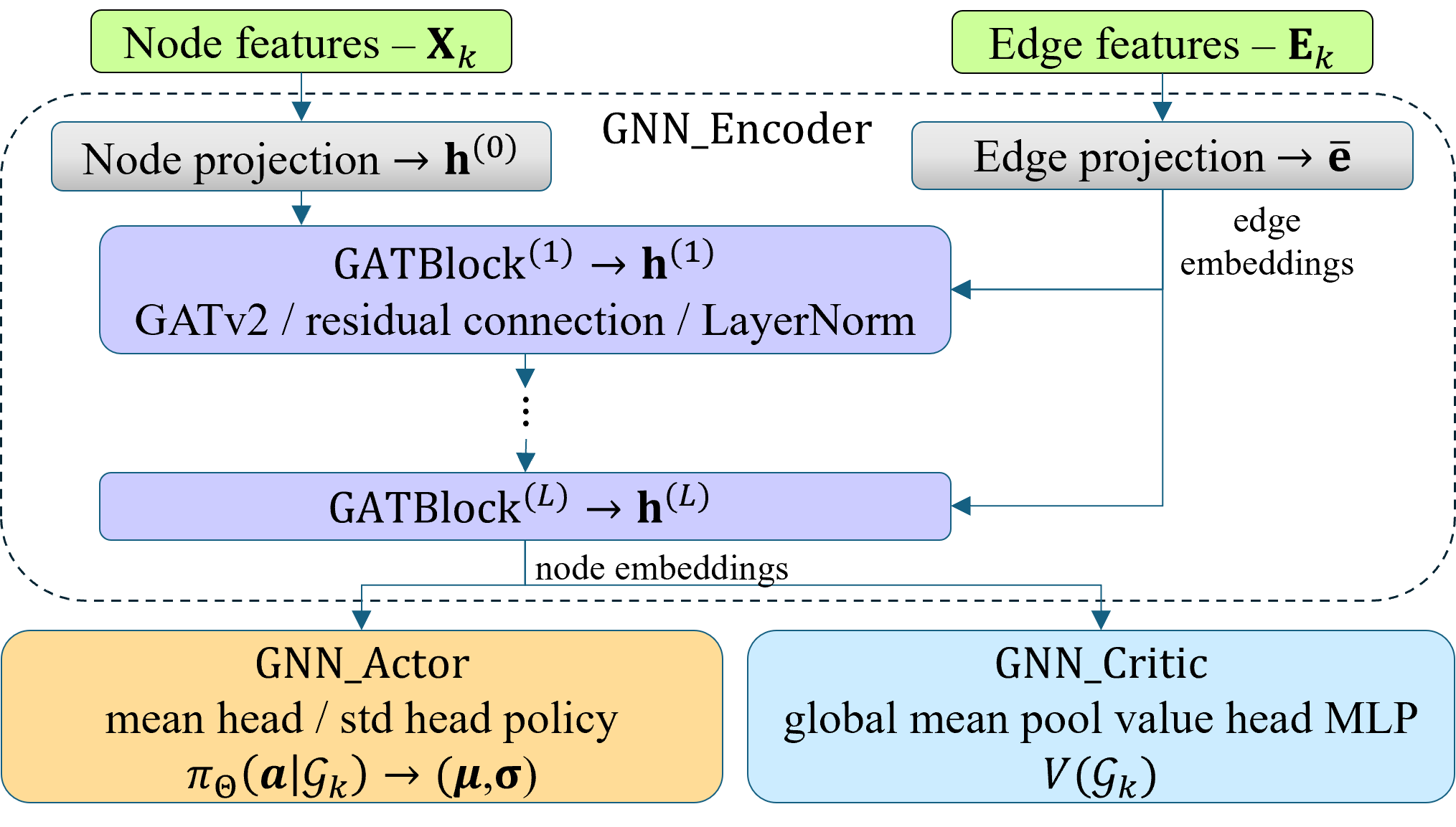}
    \caption{Proposed GNN architecture.}
    \label{fig:gnn_architecture}
\end{figure}

The proposed domain-informed feature space in Table \ref{tab:node_features} and \eqref{eq:eij} explicitly incorporates nonlinear physical constraints into the graph representation. Specifically, nodal operating states are transformed into scaled distance-to-limit metrics that map generator capability bounds and bus voltage limits to the $[0,1]$ domain. Furthermore, encoding voltage phase angles via $\sin(\theta_{i})$ provides a bounded representation of the voltage angle, with the angle reference fixed at the slack bus in all samples. Circuit overload indicators $\delta S_{ij}$, embedded directly in the edge attributes, localize transmission bottlenecks before message aggregation. These features provide the GNN with explicit information on operating conditions, constraint margins, circuit characteristics, and network congestion, enabling it to learn corrective actions. The proposed architecture follows an encoder-decoder structure consisting of a shared \texttt{GNN\_Encoder}, a \texttt{GNN\_Actor}, and a family of \texttt{GNN\_Critic} networks; see Fig.~\ref{fig:gnn_architecture}.

% -------------------------------
% Table I
\begin{table}[]
    \centering 
    \caption{Node feature vector $\mathbf{x}_i \in \mathbb{R}^{10}$}
    \label{tab:node_features}
    \vspace{-.2cm}
    \begin{tabular}{cll}
        \toprule
        \textbf{ID} & \textbf{Feature} & \textbf{Description} \\
        \midrule
        1  & $P_{d,i} / P_{d,i}^{\text{peak}}$                 & Scaled active power load \\
        2  & $Q_{d,i} / Q_{d,i}^{\text{peak}}$                 & Scaled reactive power load \\
        3  & $V_{i} / V_{i}^{\max}$                            & Scaled voltage magnitude \\
        4  & $\sin(\theta_{i})$                                & Sine of voltage phase angle \\
        5  & $(P_{g,i}^{\max}-P_{g,i}) / (P_{g,i}^{\max}-P_{g,i}^{\min})$ & Scaled $P_{g,i}$ upper margin \\
        6  & $(P_{g,i}-P_{g,i}^{\min}) / (P_{g,i}^{\max}-P_{g,i}^{\min})$ & Scaled $P_{g,i}$ lower margin \\
        7  & $(Q_{g,i}^{\max}-Q_{g,i}) / (Q_{g,i}^{\max}-Q_{g,i}^{\min})$ & Scaled $Q_{g,i}$ upper margin \\
        8  & $(Q_{g,i}-Q_{g,i}^{\min}) / (Q_{g,i}^{\max}-Q_{g,i}^{\min})$ & Scaled $Q_{g,i}$ lower margin \\
        9  & $(V_{i}^{\max}-V_{i}) / (V_i^{\max}-V_i^{\min})$ & Scaled $V_{i}$ upper margin \\
        10 & $(V_{i}-V_{i}^{\min}) / (V_i^{\max}-V_i^{\min})$ & Scaled $V_{i}$ lower margin \\
        \bottomrule
    \end{tabular}
    \vspace{2pt}
    \parbox{0.95\columnwidth}{\footnotesize
    $P_{d,i}^{\text{peak}}/Q_{d,i}^{\text{peak}}$ denote the active/reactive power peak loads at bus $i$.}
\end{table}

% -------------------------------------------------------------------------------------------------------
\subsection{GNN Encoder}
\label{subsec:GNN_encoder}

We propose two dedicated projection layers that process raw features before message passing, as follows:
\begin{align}
    \mathbf{h}_i^{(0)} &= \mathrm{ReLU}(\mathbf{W}_{\mathrm{in}} \mathbf{x}_i + \mathbf{b}_{\mathrm{in}}), \label{eq:node_proj} \\
    \bar{\mathbf{e}}_{ij} &= \mathrm{MLP}_{\mathrm{edge}}(\mathbf{e}_{ij}), \label{eq:edge_proj}
\end{align}
where $\mathrm{ReLU}(\cdot)$ is a standard \emph{rectified linear unit} activation function, $f(\mathbf{x}_i)=\max(0,\,\mathbf{W}_{\mathrm{in}} \mathbf{x}_i + \mathbf{b}_{\mathrm{in}})$, $\mathbf{W}_{\mathrm{in}} \in \mathbb{R}^{d \times 10}$, and $\mathbf{b}_{\mathrm{in}} \in \mathbb{R}^{d}$. $\mathrm{MLP}_{\mathrm{edge}}: \mathbb{R}^3 \to \mathbb{R}^d$ is a two-layer \emph{multi-layer perceptron} with ReLU activations. Note that \eqref{eq:node_proj}--\eqref{eq:edge_proj} project node and edge attributes onto a unified $d$-dimensional latent space. With this initial projection, we design a stack of \texttt{GATBlock} layers $\ell \in \{1, \dots, L\}$, each containing a GATv2 layer \cite{Brody_2021} and employing edge-aware multi-head attention with $M$ heads. Let $\mathcal{N}(i)$ denote the set of one-hop neighboring nodes connected to node $i$ by an active edge in the graph. For each attention head $m \in \{1, \dots, M\}$ in layer $\ell$, we compute the unscaled attention score
\begin{equation}
\begin{aligned}
    z_{ij}^{(\ell, m)} = \left(\mathbf{a}_{\text{att}}^{(m)}\right)^{\!\mathsf{T}} \mathrm{ReLU} \Big( 
    & \mathbf{W}_s^{(m)} \mathbf{h}_i^{(\ell-1)} + \mathbf{W}_r^{(m)} \mathbf{h}_j^{(\ell-1)} \\ & + \mathbf{W}_e^{(m)} \bar{\mathbf{e}}_{ij} + \mathbf{b}^{(m)} \Big)
    \label{eq:gat_score}
\end{aligned}
\end{equation}
between node $i$ and $j \in \mathcal{N}(i) \cup \{i\}$, where self-loops use $\bar{\mathbf{e}}_{ii} = \frac{1}{|\mathcal{N}(i)|}\sum_{j \in \mathcal{N}(i)} \bar{\mathbf{e}}_{ji}$ ($\bar{\mathbf{e}}_{ii}=\mathbf{0}$ if $\mathcal{N}(i)=\emptyset$), and $\mathbf{W}_s^{(\ell,m)}, \mathbf{W}_r^{(\ell,m)}, \mathbf{W}_e^{(\ell,m)} \in \mathbb{R}^{d_h \times d}$ and $\mathbf{a}_{\text{att}}^{(\ell,m)} \in \mathbb{R}^{d_h}$ are layer-specific weight parameters to be estimated; $d_h = d/M$ is the feature dimension of each attention head. We apply the softmax function to \eqref{eq:gat_score} over $\mathcal{N}(i) \cup \{i\}$, obtaining $\alpha_{ij}^{(\ell, m)}$, and then concatenate the outputs from all $M$ heads as follows:

\begin{equation}
    \overline{\mathbf{h}}_i^{(\ell)} = \underset{m=1}{\overset{M}{\Big{\|}}} \sum_{j \in \mathcal{N}(i) \cup \{i\}} \alpha_{ij}^{(\ell, m)} \mathbf{W}_v^{(m)} \mathbf{h}_j^{(\ell-1)},
    \label{eq:multihead_concat}
\end{equation}
where $\mathbf{W}_v^{(m)} \in \mathbb{R}^{d_h \times d}$ is a matrix of weight parameters to be estimated. Finally, each layer outputs a composition of layer normalization with ReLU using an additive residual connection:
\begin{equation}
    \mathbf{h}_i^{(\ell)} = \mathrm{LN}\left( \mathrm{ReLU}\left( \overline{\mathbf{h}}_i^{(\ell)} + \mathbf{h}_i^{(\ell-1)} \right) \right).
    \label{eq:gat_block_update}
\end{equation}

% -------------------------------
% Figure 1

% -------------------------------------------------------------------------------------------------------
\subsection{GNN Actor: Policy Network}
\label{subsec:GNN_actor}

The \texttt{GNN\_Actor} takes the final $\mathbf{h}_i^{(L)}$ and parameterizes a factorized stochastic Gaussian policy, $\pi_\Theta(\mathbf{a}_i | \mathcal{G}_k)$.\footnote{In this paper, $\Theta$ denotes the parameter set of the policy implemented by the \texttt{GNN\_Actor}, whereas $\theta$ is reserved for nodal voltage phase angles.} The policy determines normalized, continuous control actions, namely absolute setpoints to voltage magnitude, active power generation, and load shedding for each bus $i \in \mathcal{B}$. 

Let $\mathbf{a}_i = [a_{i,1},\, a_{i,2},\, a_{i,3}]^\mathsf{T}$ denote the normalized actions at bus $i \in \mathcal{B}$. During training (Section~\ref{sec:LagrangianPPOframework}), we sample $\tilde{\mathbf{a}}_i \sim \mathcal{N}\left(\boldsymbol{\mu}_i, \operatorname{diag}(\boldsymbol{\sigma}_i^2)\right)$, evaluate $\pi_\Theta$ and its entropy on $\tilde{\mathbf{a}}_i$, and clip $\mathbf{a}_i = \mathrm{clip}(\tilde{\mathbf{a}}_i, 0, 1)$ to recover physical setpoints,
\begin{align}
    V_i &= a_{i,1} (V_i^{\max} - V_i^{\min}) + V_i^{\min}, \label{eq:act_V} \\
    P_{g,i} &= a_{i,2} (P_{g,i}^{\max} - P_{g,i}^{\min}) + P_{g,i}^{\min}, \label{eq:act_Pg} \\
    P_{r,i} &= a_{i,3} P_{d,i}. \label{eq:act_Pr}
\end{align}

Two parallel multi-layer perceptrons, $\mathrm{MLP}_\mu$ and $\mathrm{MLP}_\sigma$, compute the distribution parameters using sigmoid activations for each bus $i$: the mean $\boldsymbol{\mu}_i \in [0,1]^{3}$ and bounded standard deviation $\boldsymbol{\sigma}_i \in [\boldsymbol{\sigma}_{\min}, \boldsymbol{\sigma}_{\max}]$. To enforce grid feasibility (e.g., preventing generation or voltage control at passive load buses), a binary mask vector $\mathbf{u}_i \in \{0,1\}^{3}$ filters the outputs:
\begin{align}
    \boldsymbol{\mu}_i &\leftarrow \boldsymbol{\mu}_i \odot \mathbf{u}_i, \qquad
    \boldsymbol{\sigma}_i \leftarrow \boldsymbol{\sigma}_i \odot \mathbf{u}_i + (\mathbf{1} - \mathbf{u}_i) \varepsilon, \label{eq:actor_mask}
\end{align}
where $\odot$ denotes element-wise multiplication and $\varepsilon \!=\! 10^{-6}$ ensures numerical stability. 

During agent deployment (Section~\ref{sec:reliability_deployment}), we deterministically select $\mathbf{a}_i = \boldsymbol{\mu}_i$.

% -------------------------------------------------------------------------------------------------------
\subsection{GNN Critic Family: Value Networks}
\label{subsec:GNN_critics}

To support the constrained Lagrangian PPO formulation in Section~\ref{sec:LagrangianPPOframework}, we compile global grid representations via mean pooling, $\mathbf{z}_{\mathcal{G}} = \frac{1}{|\mathcal{B}|} \sum_{i \in \mathcal{B}} \mathbf{h}_i^{(L)}$, and map to scalar value estimates, $V(\mathcal{G}_k) = \mathrm{MLP}_V(\mathbf{z}_{\mathcal{G}})$. Then, we replicate this architecture across an objective critic $V_\phi^{\mathrm{obj}}(\mathcal{G}_k)$, evaluating expected load shedding and $|\Phi|$ independent cost critics $\{V_{\psi_c}(\mathcal{G}_k)\}_{c \in \Phi}$. Each cost critic evaluates expected operational constraint violations, serving as the penalty-signal costs within the dual optimization space. We monitor four constraint families: voltage magnitude limits, generator reactive power limits, circuit (transformer and transmission line) limits, and slack-bus active power balance; that is, $\Phi = \{\mathrm{V}, \mathrm{QG}, \mathrm{CL}, \mathrm{PG}\}$.

% ===========================================================================================================================================
\section{Lagrangian PPO Training Framework}
\label{sec:LagrangianPPOframework}

Building on the GNN architecture described in the previous section, we propose an RL-GNN surrogate that learns a policy-driven mapping to approximate the solution to \eqref{eq:ACopf_fo}. The proposed framework has two distinct stages: a supervised pre-training (warm-start) phase to provide physically informed network initialization, and a constrained contextual bandit optimization stage using a primal-dual Lagrangian PPO.

% -------------------------------------------------------------------------------------------------------
%\subsection{RL Environment}
%\label{subsec:environmentactionspace}

We model the RL environment as a single-step episodic process, where $s_k$ maps directly to the structural node and edge features described in Section \ref{sec:gnn_models}. Because corrective actions \eqref{eq:act_V}--\eqref{eq:act_Pr} can be applied only in a single step, each episode terminates immediately after the agent's execution, yielding a contextual bandit paradigm that avoids temporal credit-assignment challenges.

% -------------------------------------------------------------------------------------------------------
\subsection{Supervised Pre-Training (Warm-Start)}
\label{subsec:supervisedpretraining}

A warm start allows us to mitigate high variance associated with initial random exploration. In what follows, we denote AC-OPF solutions with a star ($\star$) superscript. Let $N^{\mathrm{SP}}$ be the sum of sampled states exhibiting constraint violations, identified during the AC-PF pre-evaluation. For each sample $k\in\{1, ..., N^{\mathrm{SP}}\}$, let $\mathbf{y}_k$ be a vector of \emph{targets}, scaled AC-OPF reference control actions as in \S\ref{subsec:GNN_actor}. Also, for each sample $k$, define a \emph{graph-level target},
\begin{equation}
    \bar{y}_k \coloneqq e^{-P_{\text{shed},s_k}^{\star}} - 1,
    \label{eq:ykr}
\end{equation}
$P_{\text{shed},s_k}^{\star} = \sum_{i \in \mathcal{B}_D} \frac{P_{r,i}^{\star}}{P_{d,i}}$. The graph-level targets are reference values associated with the entire graph, computed from the AC-OPF solution's scaled total load shedding when available, and set to null otherwise. Unlike the continuous target vector $\mathbf{y}_k$, which contains scaled reference control actions at individual buses, $\bar{y}_k$ provides the supervised target for the objective critic network.

We build a warm-start dataset $\mathcal{D} = \{(\mathcal{G}_k, \mathbf{y}_k, \bar{y}_k)\}_{k=1}^{N^{\mathrm{SP}}}$ by solving \eqref{eq:ACopf_fo} with an interior-point method for each sample $k\in\{1, ..., N^{\mathrm{SP}}\}$, and scaling the obtained solutions into the range $[0,1]$ via \eqref{eq:act_V}--\eqref{eq:act_Pr}. 

We minimize the actor and objective critic networks end-to-end for $N_{\mathrm{epc}}^{\mathrm{SP}}$ epochs by minimizing the masked and standard mean-squared errors using a mini-batch of size $N_\mathrm{b}^{\mathrm{SP}}$, that is,
\begin{align}
    \mathcal{L}_{\mathrm{a}}^{\mathrm{SP}} &= \frac{1}{N_{\mathrm{mask}}} \sum_{b=1}^{N_\mathrm{b}^{\mathrm{SP}}} \sum_{i \in \mathcal{B}} \sum_{d=1}^{3} u_{i,d} \left( \mu_{b,i,d} - \mathrm{y}_{b,i,d} \right)^2, \label{eq:pt_loss_actor} \\
    \mathcal{L}_{\mathrm{c}}^{\mathrm{SP}} &= \frac{1}{N_\mathrm{b}^{\mathrm{SP}}} \sum_{b=1}^{N_\mathrm{b}^{\mathrm{SP}}} \left( V_\phi^{\mathrm{obj}}(\mathcal{G}_b) - \bar{y}_{b} \right)^2, \label{eq:pt_loss_critic}
\end{align}

\noindent where $N_{\mathrm{mask}} = N_\mathrm{b}^{\mathrm{SP}} \sum_{i \in \mathcal{B}} \sum_{d=1}^{3} u_{i,d}$ normalizes the actor loss over all active control channels across the mini-batch; $\mu_{b,i,d}$ and $\mathrm{y}_{b,i,d}$ represent, respectively, the control provided by the policy and the target solution for the $b$-th sample, $i$-th bus, and $d$-th action. To decouple training dynamics, we apply a standard epoch-wise step decay to the actor learning rate while adaptively scaling the critic learning rate proportional to the running magnitude of $\mathcal{L}_{\mathrm{c}}^{\mathrm{SP}}$.

% -------------------------------------------------------------------------------------------------------
\subsection{Primal-Dual Lagrangian PPO}
\label{subsec:lagrangianPPO}

%Crucially, rather than solving a computationally intensive AC-OPF problem for each new NS-MCS sample, a standard AC-PF is solved via the Newton-Raphson method to establish the initial pre-action state. After applying the agent's corrective setpoints, a subsequent AC-PF is executed to evaluate the post-action system state, compute the objective reward, and quantify any residual constraint violations.

After a warm start, we fine-tune the policy within a constrained contextual bandit framework over newly sampled stochastic conditions using primal-dual Lagrangian PPO \cite{Schulman_2017, Ray_2019}. Rather than relying on rigid, heuristically tuned reward penalties, the optimization maximizes the expected primary reward $r_{\text{obj}} = e^{-P_{\text{shed},s_k}} - 1$, where $P_{\text{shed},s_k} = \sum_{i \in \mathcal{B}_D} a_{i,3}$,  while respecting the expected operational-cost bounds for the constraint families $\Phi$:
\begin{equation}
    \max_\Theta \mathbb{E}_{s_k\sim\pi_\Theta}[r_{\text{obj}}] \quad \text{s.t.} \quad \mathbb{E}_{s_k\sim\pi_\Theta}[C_{c}] \le \epsilon_c, \; \forall c \in \Phi,
    \label{eq:cmdp}
\end{equation}

\noindent 
where $\epsilon_c \ge 0$ represents the permissible violation tolerance for each constraint family. The operational cost functions $C_{c}$ capture normalized violations across the grid topology in sample $s_k$, unified into a single structural expression for all constraint families $c \in \Phi$:
\begin{equation}
    C_{c} = \frac{1}{\max(1, N_c)} \sum_{i \in \mathcal{A}_c} \omega\left(\zeta_{i,c},\, \zeta_{i}^{\min},\, \zeta_{i}^{\max}\right),
    \label{eq:unified_costs}
\end{equation}
where $\mathcal{A}_c$ represents the set of monitored grid components, and $N_c$ is the instantaneous count of elements within that set violating their operating limits in sample $s_k$. To quantify these individual deviations uniformly, we compute the operational cost functions using a generalized normalized boundary violation operator $\omega$, which we define for an arbitrary operational grid variable $\zeta$ as:
\begin{equation}
    \omega(\zeta, \zeta^{\min}, \zeta^{\max}) = \frac{\max(0, \zeta - \zeta^{\max}) + \max(0, \zeta^{\min} - \zeta)}{\zeta^{\max} - \zeta^{\min}}.
    \label{eq:violation_operator}
\end{equation}

The generic variable $\zeta$ and its boundary parameters map directly to the physical system attributes as follows:

\begin{itemize}
    \item Voltage Limits: $\mathcal{A}_{\mathrm{V}} = \mathcal{B}_{\mathrm{PQ}}$, where $\zeta_i = V_i$;
    \item Reactive Generation: $\mathcal{A}_{\mathrm{QG}} = \mathcal{B}_G$, where $\zeta_i = Q_{g,i}$;
    \item Circuit Limits: $\mathcal{A}_{\mathrm{CL}} = \mathcal{L}$, where $\zeta_i = \max(|S_{ij}|, |S_{ji}|)$ and the lower boundary is identically set to $\zeta_i^{\min} = 0$;
    \item Active Generation: $\mathcal{A}_{\mathrm{PG}} = \mathcal{B}_{\mathrm{SW}}$, where $\zeta_i = P_{g,\text{SW}}$.
\end{itemize}

A cost value of $C_{c} = 0$ indicates full feasibility for that specific constraint family $c$ in sample $s_k$.

We express this constrained formulation as a saddle-point problem governed by the Lagrangian function: 
\begin{equation}
    L(\Theta, \boldsymbol{\lambda}) = \mathbb{E}[r_{\text{obj}}] - \sum_{c \in \Phi} \lambda_c (\mathbb{E}[C_{c}] - \epsilon_c),
\end{equation}

\noindent
where $\boldsymbol{\lambda} = [\lambda_c]_{c \in \Phi}$ denotes the vector of nonnegative Lagrange multipliers associated with the constraint families $\Phi$. We construct the Lagrangian advantage sequence that drives the policy update by combining the objective advantage $\hat{A}_{\mathrm{obj}} = r_{\text{obj}} - V_\phi^{\mathrm{obj}}(\mathcal{G}_k)$ with the individual cost advantages $\hat{A}_{c} = C_{c} - V_{\psi_c}(\mathcal{G}_k)$ scaled by their multipliers:
\begin{equation}
    \hat{A} = \hat{A}_{\mathrm{obj}} - \sum_{c \in \Phi} \lambda_c\, \hat{A}_{c}.
    \label{eq:lag_advantage}
\end{equation}

We update the policy parameters $\Theta$ by maximizing the standard clipped PPO objective, regularized by the differential joint entropy $H(\pi_\Theta \mid \mathcal{G}_k)$ to encourage exploration:
\begin{equation}
\begin{split}
    \mathcal{L}_{\mathrm{a}}(\Theta) &= \mathbb{E}_{s_k}\left[\min\left(\rho\hat{A}, \mathrm{clip}(\rho, 1-\epsilon_{\text{clip}}, 1+\epsilon_{\text{clip}})\hat{A}\right)\right] \\
    &\quad + \eta^{\mathrm{RL}} \mathbb{E}_{s}\left[H\left(\pi_\Theta | \mathcal{G}_k\right)\right],
\end{split}
\label{eq:ppo_loss}
\end{equation}

\noindent where $\rho = \pi_\Theta(\mathbf{a} | \mathcal{G}_k) / \pi_{\Theta_{\mathrm{old}}}(\mathbf{a} | \mathcal{G}_k)$ represents the importance-sampling probability ratio, $\eta^{\mathrm{RL}}$ is the entropy regularization weight, and $H\left(\pi_\Theta | \mathcal{G}_k\right)$ denotes the joint differential entropy of the policy given the current system topology.

We subsequently update the critic networks by minimizing the mean-squared error of their respective advantages over the sampled mini-batch. Finally, to stabilize the coupled optimization dynamics, we update the Lagrange multiplier vector $\boldsymbol{\lambda}$ once per PPO batch using projected dual gradient ascent, while tracking costs through an exponential moving average:
\begin{align}
    \bar{C}_c &\leftarrow \tau\,\bar{C}_c + (1-\tau)\,\frac{1}{N_\mathrm{b}^{\mathrm{RL}}}\sum_{k}^{N_\mathrm{b}^{\mathrm{RL}}} C_{c,k}, \label{eq:cost_ema}\\
    \lambda_c &\leftarrow \mathrm{clip}\left(\lambda_c + \eta_\lambda\,(\bar{C}_c - \epsilon_{c}),\; \lambda_{\min},\; \lambda_{\max}\right) ,\label{eq:lambda_update}
\end{align}

\noindent where $\tau \in [0,1)$ is the exponential moving average smoothing parameter and $\eta_\lambda$ represents the dual ascent learning rate. Algorithm~\ref{alg:lag_ppo} summarizes the complete primal-dual training.

% -------------------------------
% Algorithm 2
\begin{algorithm}[t]
\caption{Lagrangian PPO Training Framework}
\label{alg:lag_ppo}
\footnotesize
\begin{algorithmic}[1]

\Require Initial RL-GNN actor $\pi_\Theta$, objective critic $V_\phi^{\mathrm{obj}}$, cost critics $\{V_{\psi_c}\}_{c\in\Phi}$, general hyperparameters

\Statex \textbf{Supervised Warm-Start Phase}
\For{$k = 1$ \textbf{to} $N_{\mathrm{s}}^{\mathrm{SP}}$}
    \State Sample $s_k$; run AC-PF; \textbf{discard} if no violations
    \State Update dataset $\mathcal{D}$
\EndFor
\For{$e = 1$ \textbf{to} $N_{\mathrm{epc}}^{\mathrm{SP}}$}
    \State Compute actor loss $\mathcal{L}_{\mathrm{a}}^{\mathrm{SP}}$ and critic loss $\mathcal{L}_{\mathrm{c}}^{\mathrm{SP}}$
    \State Update $\Theta$ and $\phi$
\EndFor

\Statex \textbf{Primal-Dual Lagrangian PPO Fine-Tuning Phase}
\State Initialize optimizers and empty rollout buffer $\mathcal{R}$
\For{$e = 1$ \textbf{to} $N_{\mathrm{epd}}^{\mathrm{RL}}$}
    \State Sample $s_k$; run AC-PF; \textbf{discard} if no violations
    \State Sample action: $\mathbf{a} \sim \pi_\Theta(\mathcal{G}_k)$
    \State Compute reward $r_{\mathrm{obj}}$ and costs $\{C_{c}\}_{c\in\Phi}$
    \State Store transition in $\mathcal{R}$
    
    \If{$|\mathcal{R}| = N_{\mathrm{b}}^{\mathrm{RL}}$}
        \State Compute Lagrangian advantages $\hat{A}$
        \For{$p = 1$ \textbf{to} $N_{\mathrm{epc}}^{\mathrm{RL\text{-}PPO}}$}
            \State Compute losses $\mathcal{L}_{\mathrm{a}}$, $\mathcal{L}_{\mathrm{c}}^{\mathrm{obj}}$, and $\mathcal{L}_{\mathrm{c}}^{c}$
            \State Update network weights $\Theta, \phi, \{\psi_c\}_{c\in\Phi}$
        \EndFor
        \State Update Lagrange multipliers $\boldsymbol{\lambda}$
        \State Clear rollout storage $\mathcal{R} \leftarrow \emptyset$
    \EndIf
\EndFor

\Statex \textbf{Output:} Fine-tuned RL-GNN actor $\pi_\Theta$
\end{algorithmic}
\end{algorithm}

% ===========================================================================================================================================
\section{Proposed Accelerated Composite Reliability Assessment Framework}
\label{sec:reliability_deployment}

\begin{figure}[]
    \centering
    \includegraphics[width=1.00\linewidth]{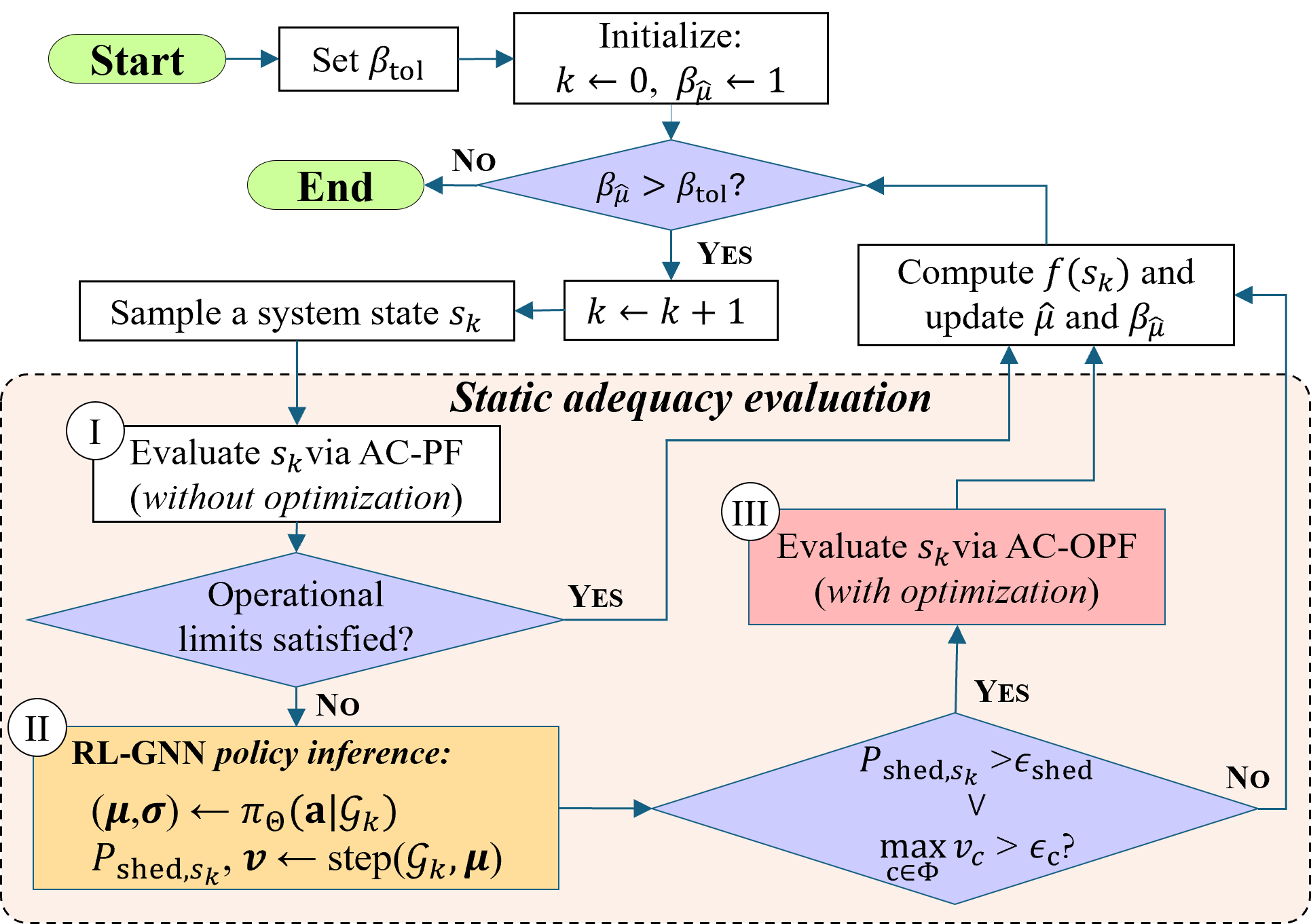}
    \caption{Proposed RL-GNN-Based Composite Reliability Assessment Framework.}
    \label{fig:smc_gnnrl}
\end{figure}

We accelerate composite reliability assessment by integrating the fully trained RL-GNN actor (Section~\ref{sec:LagrangianPPOframework}) into the static adequacy evaluation stage of the NS-MCS. The resulting framework, illustrated in Fig.~\ref{fig:smc_gnnrl}, accelerates the overall simulation while preserving the reliability assessment accuracy of the conventional AC-OPF-based approach. Because the policy parameters $\Theta$ remain fixed during deployment, the RL-GNN operates exclusively in deterministic forward-pass mode.

The proposed framework preserves the conventional composite reliability assessment procedure (Algorithm~\ref{Alg:NS-SMC}) and modifies only the static adequacy evaluation stage, highlighted in Fig.~\ref{fig:smc_gnnrl}. We implement this stage through the following prioritized three-step procedure:

\begin{enumerate}[label=\Roman*., leftmargin=*]

    \item \textit{AC-PF screening}: We first evaluate each sampled state using AC-PF. If the resulting operating point satisfies all operational limits without load shedding, we classify the state as intrinsically feasible. In this case, the state contributes zero load shedding to the reliability indices, and we bypass both the RL-GNN surrogate and the AC-OPF solver.

    \item \textit{RL-GNN policy inference}: For each state $s_k$ that exhibits at least one operational violation or requires load shedding, we construct the graph $\mathcal{G}_k$ and use the RL-GNN actor to generate a deterministic corrective action from the mean of its learned policy distribution. We clip the action to the admissible range $[0,1]$ and decode it into physical setpoints using \eqref{eq:act_V}--\eqref{eq:act_Pr}. After applying these setpoints, we compute the resulting load shedding $P_{\text{shed},s_k}$ and perform a subsequent AC-PF to quantify eventual post-action operational violations. We collect the maximum residual violations $\nu_c$, $c\in\Phi$, into $\boldsymbol{\nu}$.

    \item \textit{AC-OPF safety-shield}: To preserve the accuracy of the reliability indices, we verify the post-action grid state against strict operational tolerances and invoke the conventional AC-OPF solver (interior-point method) as a fallback if and only if:
    \begin{equation}
        %P_{\text{shed},s_k} > \epsilon_{\text{shed}} \quad \lor \quad \max_{c \in \Phi} \nu_c > \epsilon_{c},
        P_{\text{shed},s_k} > \epsilon_{\text{shed}} \quad \lor \quad \max_{c \in \Phi} (\nu_c - \epsilon_{c}) > 0,
        \label{eq:shield}
    \end{equation}
    where $\epsilon_{\text{shed}} = 5\times10^{-3}$ and $\epsilon_{c}$ are dimensionless: $\epsilon_{\text{shed}}$ bounds the sum of per-bus shedding fractions, and $\epsilon_{c}$ bounds the range-normalized violation $\nu_c$ from \eqref{eq:violation_operator}, set to $1\times10^{-3}$ for $c\in\{\mathrm{V},\mathrm{QG},\mathrm{CL}\}$ and to zero for $c=\mathrm{PG}$. Because the shield uses the maximum violation across each constraint family, a single element violation exceeding its specified tolerance is sufficient to trigger the fallback.
    
\end{enumerate}

% ===========================================================================================================================================
\section{Numerical Results}
\label{sec:results}

%This section evaluates the proposed RL-GNN-based composite reliability assessment framework across different power systems of contrasting scales and operating conditions.

% -------------------------------------------------------------------------------------------------------
%\subsection{Test Systems and Operating Scenarios}
%\label{subsec:test_systems}

We evaluate the proposed framework on the modified Wood–Wollenberg 6-bus (WW-6B), IEEE RTS 24-bus, and Illinois 200-bus (ACTIVSg200) systems, which represent different system scales and operating conditions. We developed the computational framework in Python using PYPOWER, PyTorch, PyTorch Geometric, and NumPy, and we ran all evaluations on a desktop computer with an Intel Core i7-14700K, 32 GB RAM, and an NVIDIA RTX A1000 (8 GB) GPU. The system datasets and code are available.\footnote{\url{https://github.com/FAssisRepository/ReliabilityAssessment_RL}.}

The smallest considered system is a 6-bus test system adapted from~\cite{Wood_1996}. Due to its small size, it serves as an illustrative validation case, enabling detailed inspection of corrective actions and the corresponding power-flow solutions.

We evaluate the IEEE RTS 24-bus system under two operating scenarios: i) IEEE-RTS-O, the original configuration specified in \cite{IEEE-RTS79}; and ii) IEEE-RTS-R, a heavily stressed variant in which circuit flow capacities are reduced to 60\% of their nominal ratings (excluding underground cables). This modification significantly increases the occurrence of operational constraint violations.

For the Illinois 200-bus system \cite{ACTIVSg200}, we augment the deterministic network data\footnote{\url{https://electricgrids.engr.tamu.edu/electric-grid-test-cases/activsg200/}.} with stochastic component parameters derived from IEEE-RTS reliability data, accounting for component classes and voltage levels. We also consider a severely stressed operating scenario in which active and reactive peak loads are scaled to 150\% of their nominal values, transmission line capacities are reduced to 90\% of their nominal ratings, and fixed reactive support banks are deactivated.

% -------------------------------------------------------------------------------------------------------
%\subsection{Hyperparameter Settings}
%\label{subsec:hyperparameters}

We use the following hyperparameter configuration. The GNN architecture uses $(d,L,M)=(128,4,4)$ for the WW-6B system and $(256,4,8)$ for the IEEE-RTS 24-bus and ACTIVSg200 systems. The supervised pre-training stage employs $\alpha_{\mathrm{a}}^{\mathrm{SP}}=\alpha_{\mathrm{c}}^{\mathrm{SP}}=10^{-3}$, with $(N_{\mathrm{s}}^{\mathrm{SP}},N_{\mathrm{epc}}^{\mathrm{SP}})=(300,200)$ for the WW-6B system and IEEE-RTS 24-bus systems and $(500,300)$ for ACTIVSg200. The primal-dual Lagrangian PPO stage uses common settings of $N_{\mathrm{b}}^{\mathrm{RL}}=128$, $\alpha_{\mathrm{a}}^{\mathrm{RL}}=\alpha_{\mathrm{c}}^{\mathrm{RL}}=10^{-4}$, $N_{\mathrm{epc}}^{\mathrm{RL\text{-}PPO}}=10$, $\epsilon_{\text{clip}}=0.2$, $\eta^{\mathrm{RL}}=0.001$, $\tau=0.8$, $\eta_{\lambda}=1$, $\boldsymbol{\sigma}_{\min}=[0.0001,0.0001,0.0001]$, and $\boldsymbol{\sigma}_{\max}=[0.1,0.2,0.1]$. The RL training episodes are $N_{\mathrm{epd}}^{\mathrm{RL}}=30{,}000$, $60{,}000$, and $80{,}000$ for the WW-6B system, IEEE-RTS 24-bus, and ACTIVSg200 systems, respectively. We clip the Lagrange multipliers to the range [1, 20].

% -------------------------------------------------------------------------------------------------------
\subsection{Performance Evaluation Metrics}
\label{subsec:performance_evaluation}

We assess performance along two dimensions:
\begin{enumerate}
    
    \item \textit{Corrective Action Performance}: We evaluate three policies on a fixed set of $1000$ states generated using the same training sampling procedure, against benchmark AC-OPF solutions obtained using interior-point method: i) SP-GNN, the supervised policy after warm-starting; ii) RL-GNN, the fully fine-tuned policy produced by the proposed RL framework; and iii) SL-GNN, a supervised-only baseline trained on a substantially larger dataset and for more epochs than SP-GNN to enable a fair comparison between supervised-only and RL-based training. We measure the mean absolute load-shedding gap: 
    \begin{equation}
        \Delta_{\text{shed}} = \frac{1}{N_{\mathrm{eval}}}\sum_{k=1}^{N_{\mathrm{eval}}} \left| P_{\text{shed},s_k}^{\text{MW}} - P_{\text{shed},s_k}^{\text{MW},\star} \right|,
        \label{eq:ls_gap}
    \end{equation}
    \noindent where $P_{\text{shed},s_k}^{\text{MW}}$ and $P_{\text{shed},s_k}^{\text{MW},\star}$ denote the load shedding produced by policy $\pi$ and the conventional AC-OPF solver, respectively. We also assess feasibility using the number of constraint violations and the shield-activation rate $\rho_{\mathrm{shield}}$, defined as the fraction of states requiring the AC-OPF safety-shield fallback.
    
    \item \textit{Reliability Assessment Efficiency}: We compare three reliability assessment frameworks: i) NS-MCS using the conventional AC-OPF solver for all sampled states (CONV-NS-MCS); ii) the proposed RL-GNN-based framework (RL-GNN-NS-MCS); and iii) a variant of the proposed framework that uses the SL-GNN policy instead (SL-GNN-NS-MCS).
    
\end{enumerate}

% -------------------------------------------------------------------------------------------------------
\subsection{Training Dynamics and Corrective Action Performance}
\label{subsec:training_dynamics_corrective_performance}

% ---------------------------------------
\subsubsection{WW-6B}
\label{subsubsec:correctiveperformance_RTBS_6bus}

\begin{figure}[]
    \centering

    % ----------------- Subfigure (a)
    \begin{subfigure}{0.493\columnwidth}
        \centering
        \includegraphics[width=\linewidth]{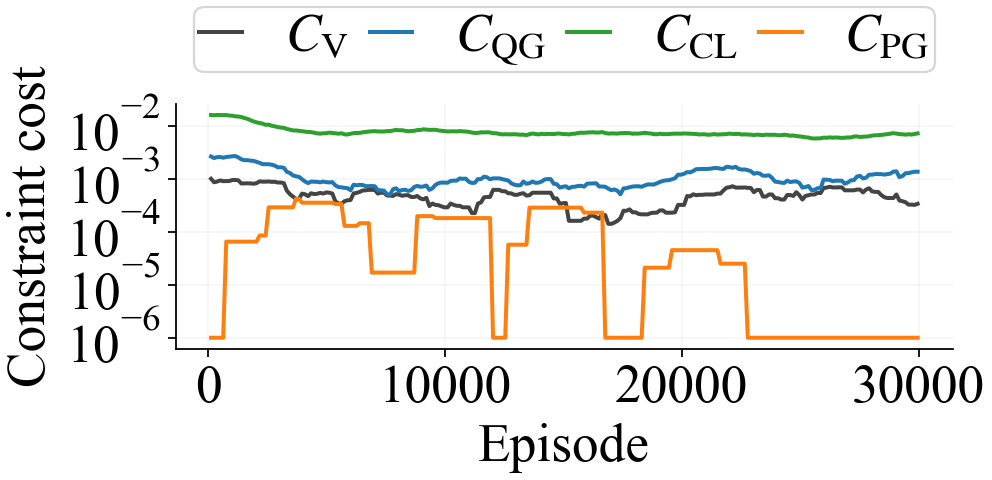}
        \caption{Per-constraint cost signals.}
        \label{fig:rbts_costs}
    \end{subfigure}
    \medskip
    % ----------------- Subfigure (b)
    \begin{subfigure}{0.493\columnwidth}
        \centering
        \includegraphics[width=\linewidth]{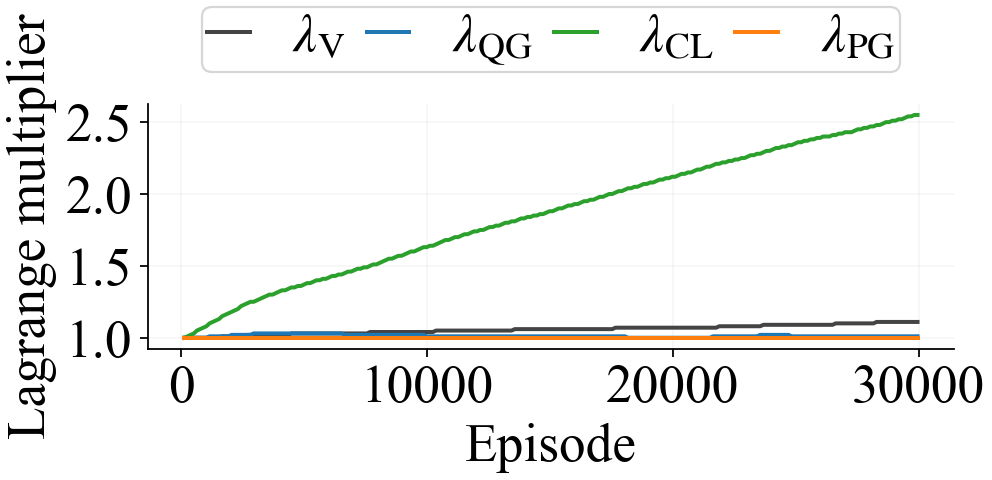}
        \caption{Lagrange multipliers.}
        \label{fig:rbts_multipliers}
    \end{subfigure}

    \caption{RL training dynamics - WW-6B system.}
    \label{fig:rbts_training_dynamics}
\end{figure}

Fig.~\ref{fig:rbts_training_dynamics} presents the evolution of the per-constraint cost signals and Lagrangian multipliers over 30,000 training episodes. We smooth the curves using a centered moving-average filter with 25 points, each representing the average over a batch of 128 samples. The cost signals (Fig.~\ref{fig:rbts_costs}) are initially dominated by the circuit constraint and decrease as training progresses. This behavior reflects the WW-6B system operating conditions, where transmission capacities primarily limit the states, while voltage constraints remain mostly inactive due to sufficient reactive power support. Accordingly, the circuit multiplier $\lambda_{\mathrm{CL}}$ increases to approximately 2.55 (Fig.~\ref{fig:rbts_multipliers}), confirming that circuit feasibility is the main challenge the policy addresses, while the voltage, reactive-power, and slack-bus multipliers remain close to 1.00.

Table~\ref{tab:rbts_corrective} summarizes the corrective performance over the 1000 unseen evaluation states. We train the purely supervised SL-GNN surrogate on 3000 samples for 1000 epochs. The RL-GNN fine-tuning significantly improves the warm-start SP-GNN policy, reducing the shield-activation rate from $74.4\%$ to $27.9\%$ and the reactive-generation violations, at the cost of more circuit-limit violations and a larger mean load-shedding deviation. Nevertheless, the supervised baseline SL-GNN achieves the best overall performance in the WW-6B system, with $\rho_{\mathrm{shield}}=18.2\%$ and a mean load-shedding deviation of $0.073$~MW. This result is attributed to the system's small size and lightly meshed structure, where the AC-OPF mapping is sufficiently simple to be accurately captured through supervised imitation. Although RL-GNN provides the flexibility to explore alternative feasible solutions, its advantages are expected to become more evident in larger and more constrained systems.

\begin{figure}[]
    \centering
    % ----------------- Subfigure (a)
    \begin{subfigure}[b]{0.49\columnwidth}
        \centering
        \includegraphics[width=\linewidth]{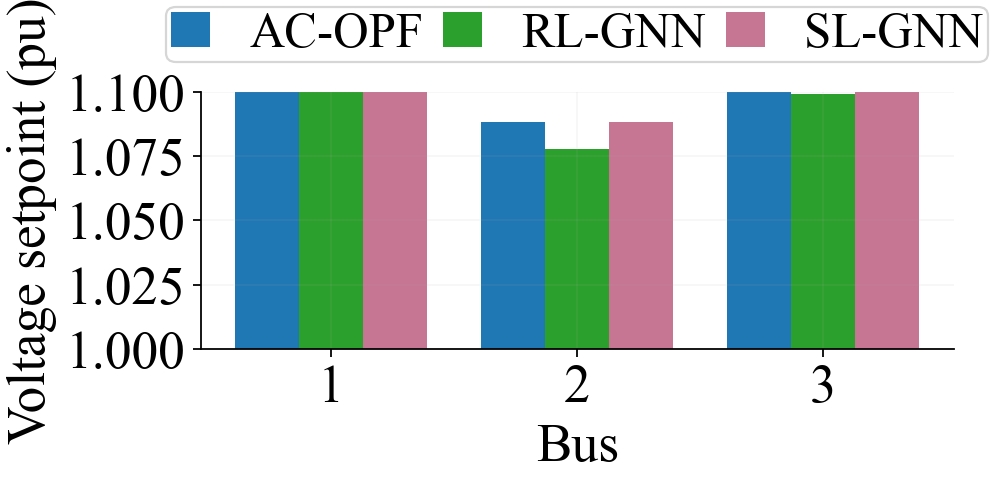}
        \caption{Voltage setpoints.}
        \label{fig:rtsr_controls_voltage}
    \end{subfigure}
    \hfill
    % ----------------- Subfigure (b)
     \begin{subfigure}[b]{0.49\columnwidth}
        \centering
        \includegraphics[width=\linewidth]{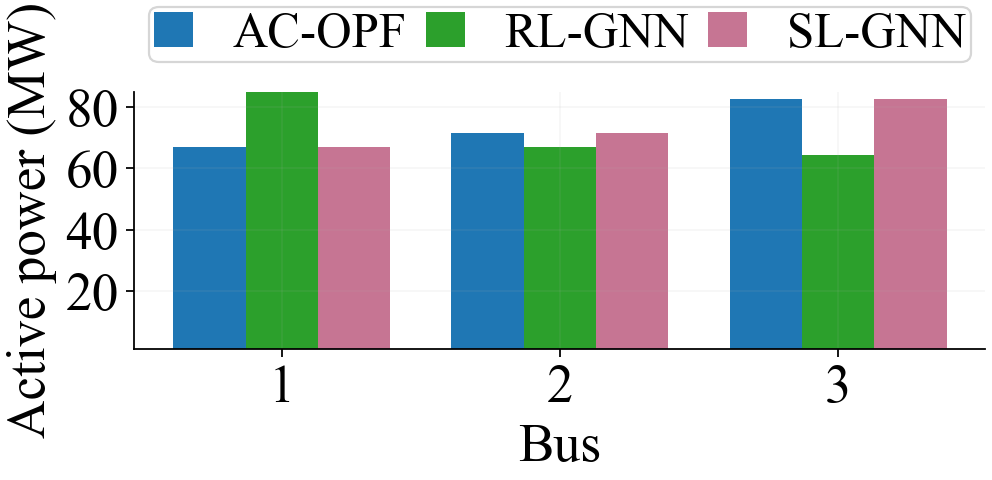}
        \caption{Active-power generation.}
        \label{fig:rtsr_controls_dispatch}
    \end{subfigure}
    \caption{Corrective controls - WW-6B system.}
    \label{fig:rbts_controls}
\end{figure}

To illustrate the differences among the corrective control policies, Fig.~\ref{fig:rbts_controls} compares the AC-OPF, RL-GNN, and SL-GNN solutions for the first of the 1000 evaluated test states, for which no load shedding is required. As expected, the SL-GNN policy closely reproduces the AC-OPF setpoints, reflecting its supervised learning objective. In contrast, the proposed RL-GNN converges to a distinct yet feasible operating point, demonstrating its ability to identify alternative corrective dispatch solutions. We observe the same behavior across the remaining samples and the other systems.

% -----------------
% Figure 3

% -----------------
% Table II
\begin{table}[]
    \centering
    \caption{Corrective performance metrics - WW-6B system}
    \label{tab:rbts_corrective} 
    \vspace{-.2cm}
    \begin{tabular}{lccc}
        \toprule
        \textbf{Metric} & \textbf{SP-GNN} & \textbf{RL-GNN} & \textbf{SL-GNN} \\
        \hline
        \multicolumn{4}{l}{\emph{Optimality}} \\
        $\Delta_{\text{shed}}$ (MW)                 & 0.306 & 1.658 & 0.073 \\
        States with $\Delta_{\text{shed}}>0.01$~MW  & 567   & 224   & 119   \\
        \hline
        \multicolumn{4}{l}{\emph{Feasibility -- States with $\nu_c > \epsilon_{c}$ for any $c \in \Phi$}} \\
        V    & 2    & 3     & 0     \\
        QG   & 38   & 12    & 24    \\
        CL   & 97   & 220   & 8     \\
        PG   & 0    & 0     & 0     \\
        \hline
        $\rho_{\mathrm{shield}}$ (\%) & 74.4 & 27.9  & 18.2\\
        \bottomrule
    \end{tabular}
\end{table}

% ----------------- 
% Figure 4

% ---------------------------------------
\subsubsection{IEEE-RTS-O}
\label{subsubsec:correctiveperformance_RTS_O}

\begin{figure}[]
    \centering

    % ----------------- Subfigure (a)
    \begin{subfigure}{0.48\columnwidth}
        \centering
        \includegraphics[width=\linewidth]{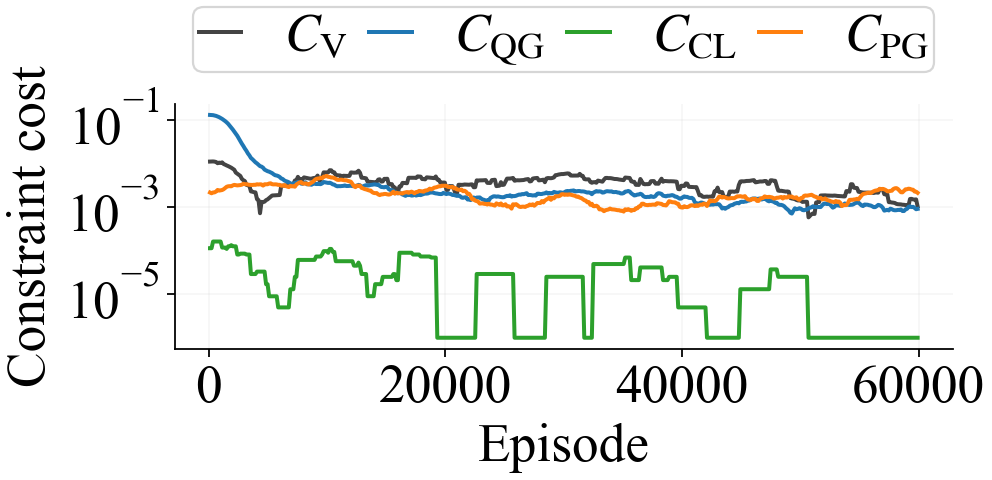}
        \caption{Per-constraint cost signals.}
        % \label{fig:rtso_costs}
    \end{subfigure}
    \medskip
    % ----------------- Subfigure (b)
    \begin{subfigure}{0.48\columnwidth}
        \centering
        \includegraphics[width=\linewidth]{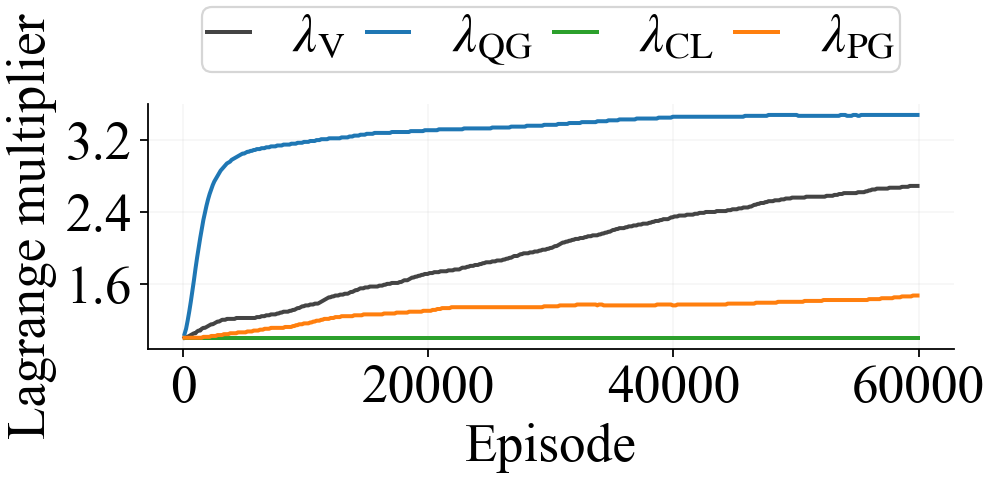}
        \caption{Lagrange multipliers.}
        % \label{fig:rtso_multipliers}
    \end{subfigure}

    \caption{RL training dynamics - IEEE-RTS-O.}
    \label{fig:rtso_training_dynamics}
\end{figure}

For this case, Fig.~\ref{fig:rtso_training_dynamics} illustrates the evolution of per-constraint RL-GNN fine-tuning over 60,000 training episodes. Unlike the 6-bus system, where circuit constraints dominate, the reactive power generation constraint ($\mathrm{QG}$) initially dominates. In contrast, the remaining constraint costs ($\mathrm{V}$, $\mathrm{CL}$, and $\mathrm{PG}$) remain comparatively small. Accordingly, $\lambda_{\mathrm{QG}}$ increases significantly, reaching 3.48 at the end of training. At the same time, $\lambda_{\mathrm{V}}$ also increases to 2.69, reflecting the strong coupling between voltage and reactive power feasibility in this network. Conversely, the circuit and active power multipliers remain relatively small ($\lambda_{\mathrm{CL}}=1.0$ and $\lambda_{\mathrm{PG}}=1.47$), indicating that these constraints are not the primary drivers of corrective control in this scenario.

Table~\ref {tab:rtso_corrective} summarizes the corrective action performance of the three policies across the 1000 evaluation states. For IEEE-RTS system, we train the purely supervised SL-GNN surrogate on 2000 samples for 600 epochs. The impact of the primal-dual Lagrangian PPO fine-tuning stage is evident from the comparison between SP-GNN and RL-GNN. The SL-GNN surrogate reduces the shield-activation rate to $39.0\%$; however, the reactive power feasibility mapping in the IEEE-RTS system is sufficiently intricate that the policy cannot accurately capture it through direct supervised learning. Consequently, the dominant residual violations remain associated with the reactive power generation constraint, affecting 197 states. In contrast, after 60,000 PPO fine-tuning episodes, the proposed RL-GNN policy achieves a shield-activation rate of only $4.9\%$. This corresponds to an almost $8\times$ reduction relative to SL-GNN, demonstrating the effectiveness of RL fine-tuning in learning corrective control policies for systems where direct imitation of the AC-OPF solver is insufficient.

% -----------------
% Figure 5

% -----------------
% Table III
\begin{table}[]
    \centering
    \caption{Corrective performance metrics - IEEE-RTS-O}
    \label{tab:rtso_corrective} 
    \vspace{-.2cm}
    \begin{tabular}{lccc}
        \toprule
        \textbf{Metric} & \textbf{SP-GNN} & \textbf{RL-GNN} & \textbf{SL-GNN} \\
        \hline
        \multicolumn{4}{l}{\emph{Optimality}} \\
        $\Delta_{\text{shed}}$ (MW)                 & 0.482 & 0.071 & 0.200 \\
        States with $\Delta_{\text{shed}}>0.01$~MW  & 1000  & 1     & 51    \\
        \hline
        \multicolumn{4}{l}{\emph{Feasibility -- States with $\nu_c > \epsilon_{c}$ for any $c \in \Phi$}} \\
        V    & 2    & 0     & 0     \\
        QG   & 175  & 19    & 197   \\
        CL   & 0    & 0     & 0     \\
        PG   & 95   & 35    & 80    \\
        \hline
        $\rho_{\mathrm{shield}}$ (\%) & 100.0 & 4.9  & 39.0\\
        \bottomrule
    \end{tabular}
\end{table}

% ---------------------------------------
\subsubsection{IEEE-RTS-R}
\label{subsubsec:correctiveperformance_RTS_R}

\begin{figure}[]
    \centering

    % ----------------- Subfigure (a)
    \begin{subfigure}{0.48\columnwidth}
        \centering
        \includegraphics[width=\linewidth]{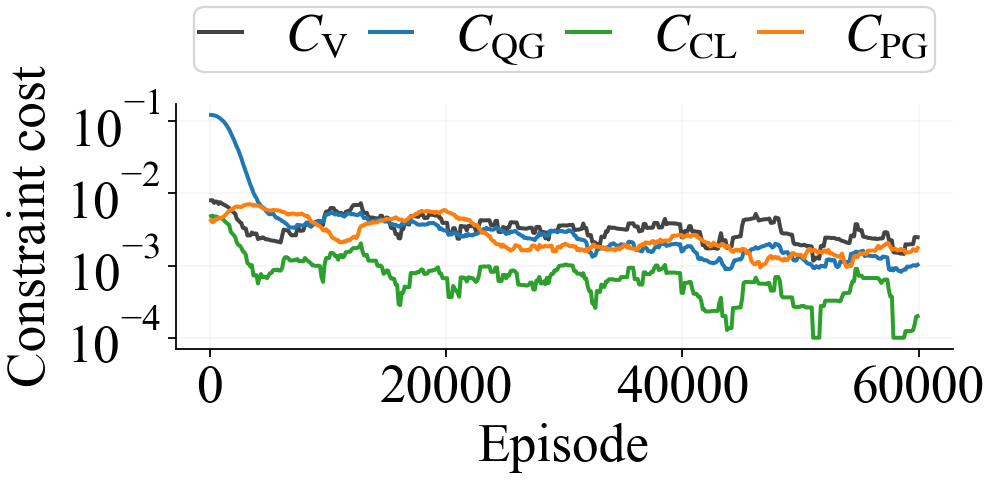}
        \caption{Per-constraint cost signals.}
        % \label{fig:rtso_costs}
    \end{subfigure}
    \medskip
    % ----------------- Subfigure (b)
    \begin{subfigure}{0.48\columnwidth}
        \centering
        \includegraphics[width=\linewidth]{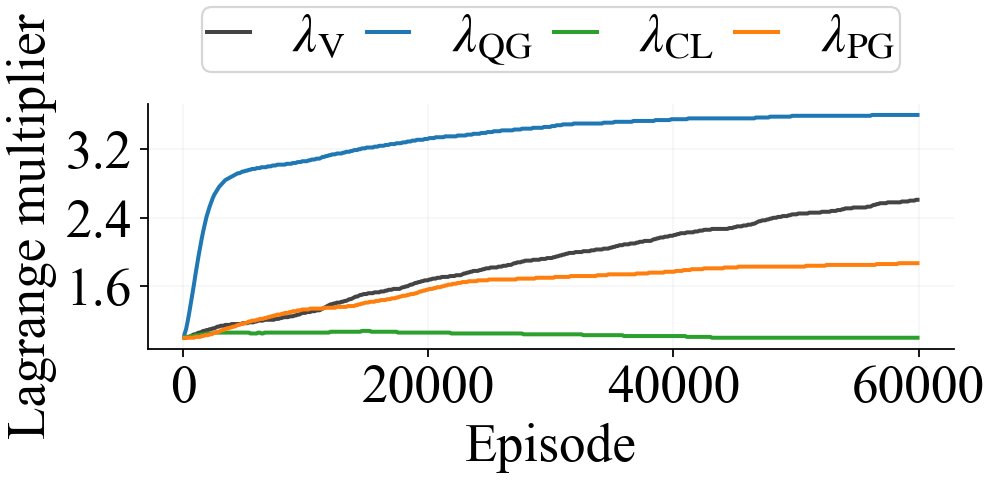}
        \caption{Lagrange multipliers.}
        % \label{fig:rtso_multipliers}
    \end{subfigure}

    \caption{RL training dynamics - IEEE-RTS-R.}
    \label{fig:rtsr_training_dynamics}
\end{figure}

Fig.~\ref{fig:rtsr_training_dynamics} shows the training dynamics for this scenario, while Table~\ref{tab:rtsr_corrective} summarizes corrective-action performance across the 1000 evaluation states. The grid modification in this scenario substantially tightens the feasible operating region and introduces circuit overloads as a binding constraint class. The dominant effect of the capacity reduction is the emergence of circuit violations, which are virtually absent in IEEE-RTS-O. As shown, the number of states with residual circuit violations increases from $0$ in IEEE-RTS-O to $129$ for the untuned warm-start SP-GNN and to $48$ for the supervised baseline SL-GNN. Consequently, circuit capacity violations become a source of infeasibility in the latter model.

In contrast, the proposed RL-GNN policy eliminates residual circuit violations in all evaluated states. This result shows that the policy captures the impact of the tighter circuit constraints and adjusts its control actions accordingly, even though the associated Lagrangian multiplier is lower than that for reactive-power violations, which remain the primary source of infeasibility. Again, the proposed RL-GNN policy resolves more states without invoking the AC-OPF than the SL-GNN policy, with a shield-activation rate of $\rho_{\mathrm{shield}} = 2.2\%$ versus $\rho_{\mathrm{shield}} = 44.5\%$, respectively.

% -----------------
% Figure 6

% -----------------
% Table IV
\begin{table}[]
    \centering
    \caption{Corrective performance metrics - IEEE-RTS-R}
    \label{tab:rtsr_corrective} 
    \vspace{-.2cm}
    \begin{tabular}{lccc}
        \toprule
        \textbf{Metric} & \textbf{SP-GNN} & \textbf{RL-GNN} & \textbf{SL-GNN} \\
        \hline
        \multicolumn{4}{l}{\emph{Optimality}} \\
        $\Delta_{\text{shed}}$ (MW)                 & 0.631 & 0.148 & 0.167 \\
        States with $\Delta_{\text{shed}}>0.01$~MW  & 1000  & 2     & 129   \\
        \hline
        \multicolumn{4}{l}{\emph{Feasibility -- States with $\nu_c > \epsilon_{c}$ for any $c \in \Phi$}} \\
        V    & 2    & 0     & 0     \\
        QG   & 402  & 12    & 199    \\
        CL   & 129  & 0     & 48    \\
        PG   & 91   & 10    & 75    \\
        \hline
        $\rho_{\mathrm{shield}}$ (\%) & 100.0 & 2.2  & 44.5\\
        \bottomrule
    \end{tabular}
\end{table}

% ---------------------------------------
\subsubsection{ACTIVSg200}
\label{subsubsec:correctiveperformance_Illinois_200bus}

\begin{figure}[]
    \centering

    % ----------------- Subfigure (a)
    \begin{subfigure}{0.48\columnwidth}
        \centering
        \includegraphics[width=\linewidth]{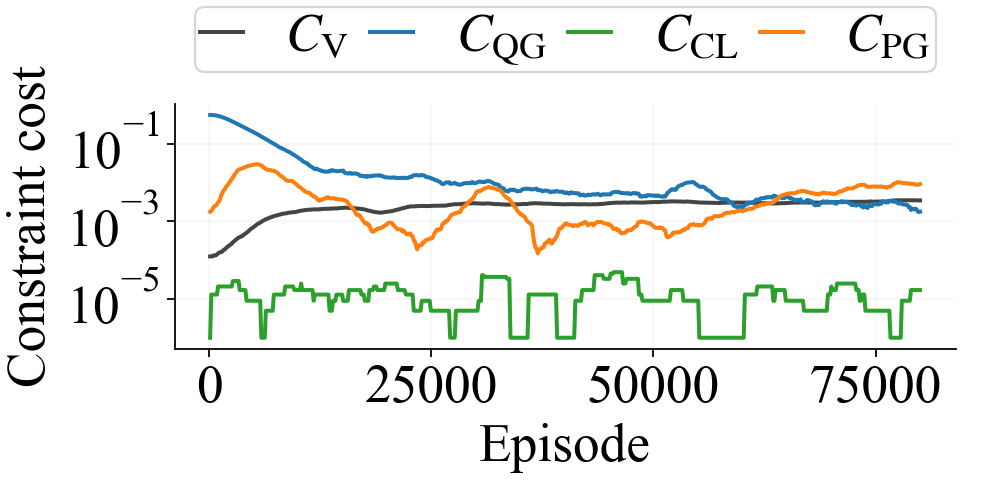}
        \caption{Per-constraint cost signals.}
        \label{fig:200b_costs}
    \end{subfigure}
    \medskip
    % ----------------- Subfigure (b)
    \begin{subfigure}{0.48\columnwidth}
        \centering
        \includegraphics[width=\linewidth]{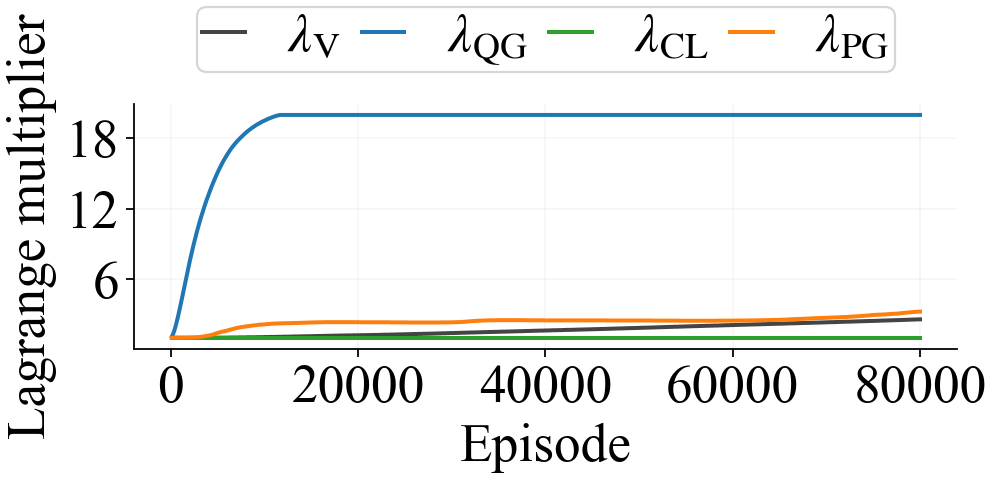}
        \caption{Lagrange multipliers.}
        \label{fig:200b_multipliers}
    \end{subfigure}

    \caption{RL training dynamics - ACTIVSg200.}
    \label{fig:200b_training_dynamics}
\end{figure}

The expanded scale and highly meshed topology of this system introduce a significantly higher-dimensional action space and more complex constraint interactions than the previous cases, making it a challenging evaluation of the proposed method's scalability. For this system, Fig.~\ref{fig:200b_training_dynamics} presents the RL-GNN training dynamics over 80,000 training episodes. Table~\ref{tab:200b_corrective} summarizes the corrective control performance, with the SL-GNN surrogate trained on 2000 samples for 1000 epochs.

% -----------------
% Figure 7

% -----------------
% Table V
\begin{table}[]
    \centering
    \caption{Corrective performance metrics - ACTIVSg200}
    \label{tab:200b_corrective} 
    \vspace{-.2cm}
    \begin{tabular}{lccc}
        \toprule
        \textbf{Metric} & \textbf{SP-GNN} & \textbf{RL-GNN} & \textbf{SL-GNN} \\
        \hline
        \multicolumn{4}{l}{\emph{Optimality}} \\
        $\Delta_{\text{shed}}$ (MW)                 & 0.007 & 0.001 & 0.002 \\
        States with $\Delta_{\text{shed}}>0.01$~MW  & 49    & 1     & 1     \\
        \hline
        \multicolumn{4}{l}{\emph{Feasibility -- States with $\nu_c > \epsilon_{c}$ for any $c \in \Phi$}} \\
        V    & 2    & 1     & 0     \\
        QG   & 695  & 16    & 737   \\
        CL   & 1    & 1     & 1     \\
        PG   & 0    & 105   & 0     \\
        \hline
        $\rho_{\mathrm{shield}}$ (\%) & 77.0 & 11.5  & 73.7\\
        \bottomrule
    \end{tabular}
\end{table}

% -----------------
% Table VI
\begin{table*}[t]
    \centering
    \caption{Reliability assessment results}
    \label{tab:computational_results}
    \vspace{-.2cm}
    \begin{tabular}{llccc}
        \toprule
        \textbf{System/Scenario} & \textbf{Metric} &
        \textbf{CONV-NS-MCS (\textit{benchmark})} &
        \textbf{RL-GNN-NS-MCS (\textit{proposed})} &
        \textbf{SL-GNN-NS-MCS} \\
        \hline

         \multirow{6}{*}{WW-6B system}
        & \# AC-PF calls: $N$
            & --- & 66,783 & 66,783 \\
        & \# GNN inferences
            & --- & 8200   & 8200    \\
        & \# AC-OPF calls
            & 66,639 & 2039 & 1269 \\
        & Training time (s)
            & --- & 4147.75 & 4576.73\\
        & Reliab. assessment (s)
            & 24,573.80 & 1343.85 & 797.85 \\
        & Total time (h)
            & 6.83 & 1.53 & \textbf{1.49} \\
        & LOLP (p.u.)
            & $1.765\times10^{-2}$ & $1.764\times10^{-2}$ & $1.764\times10^{-2}$ \\
        & EPNS (MW)
            & $4.473\times10^{-1}$ & $4.468\times10^{-1}$ & $4.468\times10^{-1}$ \\
        \hline

        \multirow{6}{*}{IEEE-RTS-O}
        & \# AC-PF calls: $N$
            & --- & 255,457 & 255,457 \\
        & \# GNN inferences
            & --- & 253,800 & 253,800 \\
        & \# AC-OPF calls
            & 255,425 & 15,093 & 102,149 \\
        & Training time (s)
            & --- & 6268.10 & 3793.00 \\
        & Reliab. assessment (s)
            & 45,238.32 & 6066.04 & 21,484.53 \\
        & Total time (h)
            & 12.57 & \textbf{3.43} & 7.02 \\
        & LOLP (p.u.)
            & $2.882\times10^{-3}$ & $2.881\times10^{-3}$ & $2.881\times10^{-3}$ \\
        & EPNS (MW)
            & $3.301\times10^{-1}$ & $3.300\times10^{-1}$ & $3.300\times10^{-1}$ \\
        \hline

        \multirow{6}{*}{IEEE-RTS-R}
        & \# AC-PF calls: $N$
            & --- & 191,375 & 191,375 \\
        & \# GNN inferences
            & --- & 191,300 & 191,300 \\
        & \# AC-OPF calls
            & 191,331 & 6681 & 85,510 \\
        & Training time (s)
            & --- & 5611.18 & 3817.88 \\
        & Reliab. assessment (s)
            & 35,669.34 & 3639.23 & 17,343.66 \\
        & Total time (h)
            & 9.91 & \textbf{2.57} & 5.88 \\
        & LOLP (p.u.)
            & $3.768\times10^{-3}$ & $3.773\times10^{-3}$ & $3.773\times10^{-3}$ \\
        & EPNS (MW)
            & $4.382\times10^{-1}$ & $4.388\times10^{-1}$ & $4.388\times10^{-1}$ \\
        \hline

        \multirow{6}{*}{ACTIVSg200}
        & \# AC-PF calls: $N$
            & --- & $2.00\times10^{6}$ & $2.00\times10^{6}$ \\
        & \# GNN inferences
            & --- & $1.95\times10^{6}$ & $1.95\times10^{6}$ \\
        & \# AC-OPF calls
            & $2.00\times10^{6}$ & $2.35\times10^{5}$ & $1.41\times10^{6}$ \\
        & Training time (h)
            & --- & 18.44 & 8.82 \\
        & Reliab. assessment (h)
            & 280.92 & 44.91 & 209.44 \\
        & Total time (h)
            & 280.92 & \textbf{63.35} & 218.26 \\
        & LOLP (p.u.)
            & $\mathrm{5.905}\times10^{-4}$ & $5.640\times10^{-4}$ & $\mathrm{5.725}\times10^{-4}$ \\
        & EPNS (MW)
            & $\mathrm{2.571}\times10^{-3}$ & $2.230\times10^{-3}$ & $\mathrm{2.497}\times10^{-3}$ \\
        \bottomrule
    \end{tabular}
\end{table*}

For this system, reactive power generation constraints represent the main challenge during the initial stages of RL training, as indicated by the elevated cost signal and the growth of the corresponding Lagrange multiplier, which reaches its established maximum value of 20. After training, these violations are largely mitigated. The SL-GNN surrogate effectively reproduces the AC-OPF behavior for load shedding, voltage magnitude, circuit loading, and active power generation constraints. However, supervised imitation cannot fully capture the highly nonlinear and coupled reactive power feasibility boundaries of this large-scale system. In contrast, the proposed RL-GNN policy exploits interaction with the environment to discover corrective dispatch solutions that better satisfy these constraints. This adaptation introduces a localized trade-off, shifting part of the active-power balancing burden to the slack generator and causing occasional $\mathrm{PG}$ violations, along with marginal voltage and circuit-loading violations. Overall, RL fine-tuning significantly enhances surrogate corrective capability over pure imitation learning across complex, nonlinear grid constraints. By learning policies with larger safety margins, it reduces infeasible evaluation states to 115 ($6.4\times$ lower than SL-GNN).

In summary, the comparative evaluation highlights two main findings. First, the dual Lagrangian mechanism dynamically adapts to system-specific bottlenecks by focusing policy updates on dominant binding constraints, enabling the RL-GNN to adjust its corrective actions to prevailing operational limitations. Second, while supervised imitation fails to generalize nonlinear feasibility boundaries in complex grids, the RL-GNN explores the state-action space to discover feasible dispatches with larger safety margins, significantly enhancing robustness to function-approximation errors.

% -------------------------------------------------------------------------------------------------------
\subsection{Reliability Assessment Efficiency}
\label{subsec:reliability_assessment_efficiency}

Table~\ref{tab:computational_results} summarizes the reliability and computational results for all test systems and scenarios using CONV-NS-MCS, RL-GNN-NS-MCS, and SL-GNN-NS-MCS.

For the $66{,}783$ sampled states in the WW-6B system, both GNN-based frameworks evaluate the GNN policy for the 8200 states (12.3\%) that fail the initial AC-PF screening. Among these states, shield violations require full AC-OPF evaluations for 1269 cases under SL-GNN-NS-MCS and 2039 cases under RL-GNN-NS-MCS, corresponding to reductions of 98.1\% and 96.9\%, respectively, relative to the reference method. Although SL-GNN achieves a lower shield-activation rate, the initial Newton-Raphson AC-PF screening accounts for most of the computational savings in this system. Consequently, the end-to-end computational performance of RL-GNN-NS-MCS and SL-GNN-NS-MCS remains comparable.

For the IEEE-RTS 24-bus system, the reduced-capacity scenario exhibits lower reliability than IEEE-RTS-O, as expected, and its higher failure probability reduces the estimator relative variance, allowing NS-MCS to converge with fewer sampled states. Unlike the WW-6B system, almost all IEEE-RTS samples fail the AC-PF screening step and require GNN policy inference, with rates of 99.4\% for IEEE-RTS-O and 99.96\% for IEEE-RTS-R. Therefore, computational savings come primarily from the surrogate corrective policy rather than the initial screening stage. In terms of end-to-end performance, RL-GNN-NS-MCS achieves the lowest computational cost, providing speedups of \(3.66\times\) and \(3.86\times\) over the reference method for IEEE-RTS-O and IEEE-RTS-R, respectively.

Finally, for the ACTIVSg200 system, \(97.3\%\) of the sampled states require GNN inference because they operate near reactive power limits. The LOLP estimate converges within the target uncertainty (\(\beta_{\mathrm{LOLP}}=2.98\%\)), whereas EPNS exhibits slower convergence, reaching \(\beta_{\mathrm{EPNS}}=24.6\%\) at the imposed limit of \(2.00\times10^{6}\) samples. This behavior is inherent to the EPNS metric, which is dominated by rare high-impact contingencies associated with localized transmission bottlenecks and therefore presents higher variance than LOLP \cite{McMillan_2026}. Nevertheless, the proposed framework preserves the statistical characteristics of these extreme events. Excluding the states resolved by the preliminary AC-PF (about 2.5\%), the RL-GNN setpoints are accepted without AC-OPF correction in $87.9\%$ of the cases, versus $27.7\%$ for the SL-GNN. This yields an end-to-end speedup of $4.43\times$ over CONV-NS-MCS.

Overall, these results indicate that the proposed framework's computational benefits become more relevant as system operational complexity increases. By reducing shield-activation rates in more challenging test systems, the RL-GNN translates improved policy robustness into substantial end-to-end speedups while preserving the statistical accuracy of the resulting reliability indices.

% ===========================================================================================================================================
\section{Conclusions and Future Work}
\label{sec:conclusion}

This paper proposes an efficient framework for composite reliability assessment of modern large-scale power systems based on a reinforcement learning-driven graph neural network (RL-GNN) surrogate for nonlinear optimal power flow (AC-OPF) static adequacy assessment. The proposed approach combines a GNN architecture that incorporates network topology and power-flow diagnostic information with a supervised warm-start stage and a primal-dual Lagrangian PPO fine-tuning stage. In addition, a power-flow screening procedure avoids unnecessary AC-OPF evaluations, while an AC-OPF shield ensures feasibility and preserves the accuracy of the conventional assessment methodology.

We validate the proposed approach on diverse power systems with different sizes and characteristics. The results demonstrate that the RL-GNN achieves substantially lower fallback solver activation rates than the purely supervised GNN surrogate in systems operating under more challenging conditions, while maintaining statistically equivalent reliability indices. Reinforcement learning becomes more attractive as system nonlinear operational complexity increases, for which supervised learning has greater difficulty accurately representing the highly coupled feasible operating region. Consequently, the proposed framework significantly reduces the number of AC-OPF evaluations and overall computational time while preserving the fidelity of nonlinear composite reliability assessment. Future work will investigate extensions to sequential reliability assessment and transfer learning strategies to improve generalization across different power system configurations in a planning environment.

\bibliographystyle{IEEEtran}
\bibliography{references}

\end{document}